\documentclass[preprint,12pt]{elsarticle}
\usepackage[normalem]{ulem}
\usepackage{fontspec}
\usepackage{graphicx}
\usepackage{bm}
\usepackage{color}
\usepackage{xcolor}
\usepackage{amsmath}
\usepackage{amssymb}

\usepackage{lipsum}
\usepackage{gensymb}
\usepackage[polish]{babel}
\usepackage{multirow}

\usepackage{scrextend}

\usepackage[urlcolor=blue,colorlinks=true,citecolor=blue,linkcolor=blue,pdfstartview={FitH},bookmarks=false]{hyperref}
\usepackage{orcidlink}
\usepackage{url}
\def\url#1{}
\begin{document}

    \title{ Magnetic and electrical transport properties of
single-crystalline half-Heusler antimonide HoNiSb}
	\author{Abhinav Agarwal\orcidlink{0009-0006-6332-9374}}
    \author{Prabuddha Kant Mishra\orcidlink{0000-0002-4253-3409}}
    \author{Maciej J. Winiarski \orcidlink{0000-0001-6935-4825}}
	\author{Orest Pavlosiuk \orcidlink{0000-0001-5210-2664}}
    \author{Piotr Wiśniewski\orcidlink{0000-0002-6741-2793}} 
	\author{Dariusz Kaczorowski \orcidlink{0000-0002-8513-7422}}
    \affiliation{Institute of Low Temperature and Structure Research, Polish Academy of Sciences, Okólna 2, 50-422 Wrocław, Poland}

\begin{abstract}
Single crystals of the half-Heusler antimonide HoNiSb were synthesized via the flux method and investigated through magnetization, heat capacity, and electrical transport measurements. HoNiSb undergoes antiferromagnetic ordering at $T_{\rm N}$ = 5~K and shows poor-metallic behavior, contrary to earlier studies on polycrystalline material. Furthermore, an external magnetic field likely induces a reconstruction of its Fermi surface. Density functional theory (DFT) calculations indicate that defects such as Ni interstitials and Ni vacancies have relatively low formation energies, suggesting their favorable formation in single crystals. These point defects substantially modify the electronic structure, thereby affecting the physical properties of the material.
\end{abstract}

\maketitle

\section{Introduction}
Half-Heusler (HH) compounds with general formula $XYZ$ ($X$ = rare-earth/transition metal, $Y$ = transition metal and $Z$= $s$ or $p$- group element) typically crystallize in a cubic MgAgAs-type structure with the space group $F\bar{4}3m$. 
These materials have long been studied due to their high Curie-temperatures, half-metallicity, and large spin polarization \cite{Galanakis2006}. Devices based on these materials are considered to be useful for spintronics \cite{Hirohata2013}, giant magnetoresistance (GMR) \cite{Hordequin1998}, and magnetic tunnel junctions (MTJs) \cite{Tanaka1999}. Furthermore, their physical and electronic properties can be easily tuned by changing the constituent elements. 

Rare-earth-containing intermetallic compounds with diverse crystal structures exhibit a wide range of intriguing magnetic properties, including a large magnetocaloric effect.  Owing to the localized nature of the 4$f$ electrons, these compounds generally undergo magnetic ordering at low temperatures. Their excellent magnetocaloric performance makes them promising candidates for solid-state magnetic refrigeration, and they have been extensively studied in both Heusler \cite{synoradzki2018} and non-Heusler compounds \cite{Chen2026, Li2026, Yang2026}.

In recent years, rare-earth ($RE$)-based HH phases have attracted significant attention due to their multifunctional properties \cite{Graf2011, Singh2020}, which encompass high carrier mobility \cite{shekhar2012, Hou2015}, superconductivity \cite{xu2014, Nakajima2015, Pavlosiuk2016}, and thermoelectricity \cite{Mastronardi1999, Ciesielski2020, Wang2023, Pavlosiuk2025}. Furthermore, HH materials incorporating heavy elements are predicted to host nontrivial electronic band structures \cite{Lin2010, Chadov2010}. 
A well-documented feature of HH compounds is their susceptibility to inherent structural defects, including vacancies and antisite disorder \cite{Harmening2009, Xie2014}. These defects can modify the electronic properties of a given HH material by inducing  shifts in its chemical potential \cite{Kim2024}.

In the case of HH antimonides $RE$NiSb, the impact of intrinsic structural disorder, namely off-stoichiometry, Ni interstitials, and antiphase domains, on the physical properties of polycrystalline samples was first recognized by Pierre and Karla \cite{Pierre2000}. Subsequently, the presence of crystalline defects in related compounds was microscopically demonstrated through the observation of Solomon quadrupolar echoes in nuclear magnetic resonance (NMR) spectra, which indicated a finite electric field gradient at positions of locally broken cubic point symmetry \cite{Koyama2011, Nowak2013}. One significant consequence of structural disorder in these materials is enhanced thermoelectric performance, which stems from reduced thermal conductivity, as defects act as additional phonon-scattering centers \cite{Bos2014, Ciesielski1, Sportouch1998}.
    
Recently, we undertook a systematic study of $RE$NiSb compounds grown as single crystals. In our investigation of DyNiSb \cite{Agarwal2025}, we demonstrated that Ni vacancies drastically alter the electronic band structure, inducing a finite density of states at the Fermi level. This, in turn, changes the electrical transport behavior from the semiconducting-like character previously reported for DyNiSb polycrystals \cite{skolozdra1997} to the metallic behavior observed in single-crystalline specimens \cite{Agarwal2025}. 

Motivated by these findings, in the present work, we extend our research to HoNiSb single crystals. Contrary to the semiconducting behavior reported previously for polycrystals \cite{Karla1998, Pierre2000}, our single-crystal study reveals metallic-like conductivity and positive magnetoresistance.

\section{Experimental}
\begin{figure}
\includegraphics[width=\linewidth]{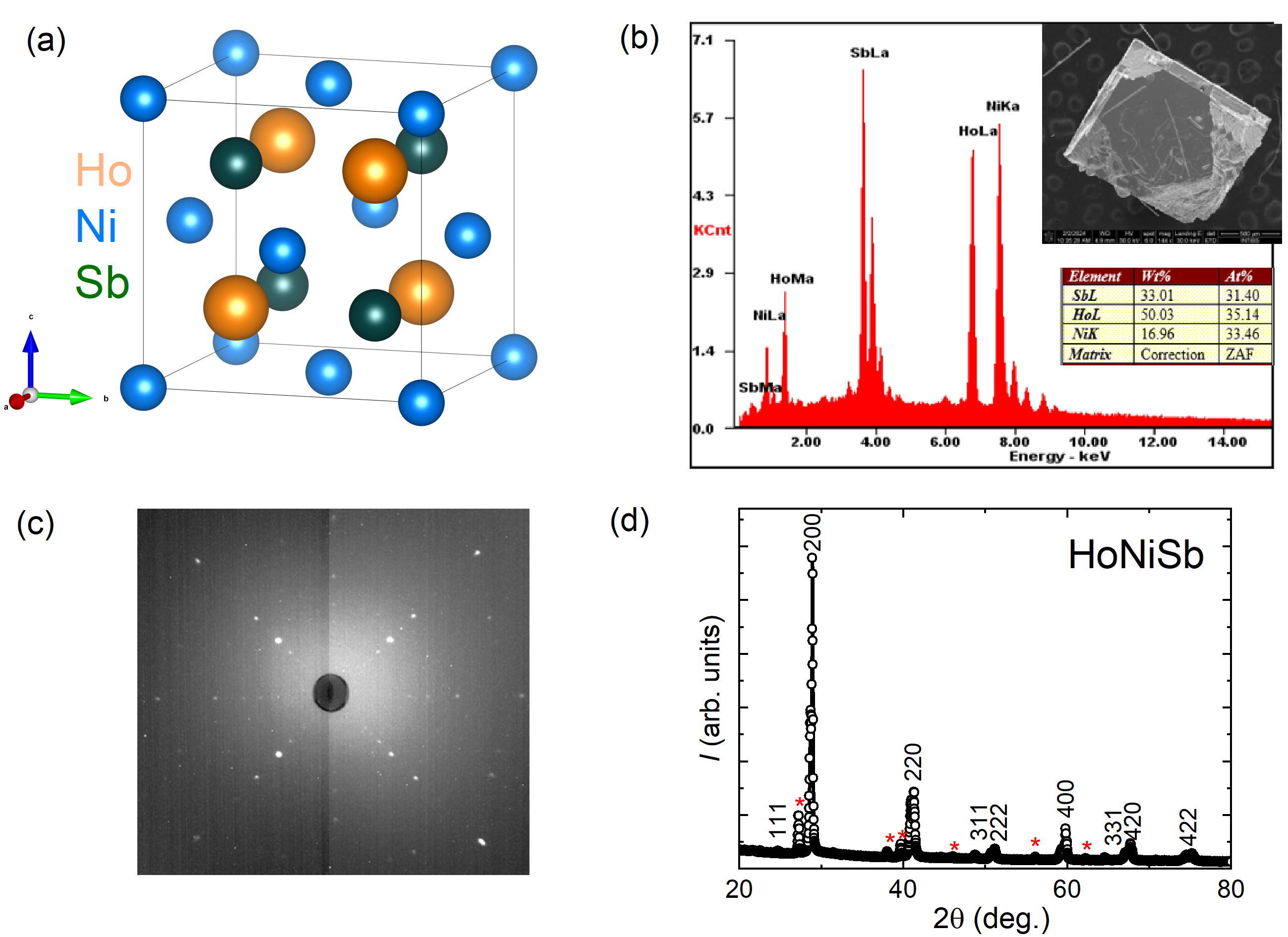}
\caption{a) Crystal structure of HoNiSb. (b) EDX spectrum, SEM image and the chemical composition of the HoNiSb single crystals examined. (c) Exemplary Laue diffraction pattern collected for (001) plane of HoNiSb. (d) Powder X-ray diffraction pattern of HoNiSb. The \textit{hkl} indices denote the Bragg peaks of the MgAgAs-type crystal structure. Red asterisks mark spurious peaks due to residual Bi-flux.}
\label{edx}
\end{figure}

Single crystals of HoNiSb were synthesized using the Bi-flux technique \cite{Agarwal2025}. 
High-purity elements were taken in a molar ratio Ho:Ni:Sb:Bi as 1:1:1.05:20. To begin with, a polycrystalline ingot was prepared by arc melting. This ingot was ground using an agate mortar and subsequently mixed with the Bi flux. 
The mixture was then loaded into an alumina crucible, which was sealed in a quartz ampule under vacuum. The sealed ampule was heated to 1150$\degree$C over 24 hours. The sample was held at this temperature for 48 hours, then slowly cooled to 650$\degree$C at a rate of 2$\degree$C$/$h. 
The tube was taken out at this temperature from the furnace, and the excess flux was removed by centrifugation, yielding millimeter-sized bulk cubic single crystals.
The chemical composition of the samples was investigated using an FEI scanning electron microscope equipped with an EDAX Genesis XM4 energy-dispersive spectrometer (EDS). The average chemical stoichiometry of single crystals were Ho:Ni:Sb 1.0:0.98:0.96  which is close to the ideal 1:1:1 composition [see Fig.~\ref{edx} (b)]. The crystal quality and direction of the as-grown single crystals were confirmed by the Laue back scattering diffraction method using a Proto Manufacturing Laue-COS system. The Laue pattern, as shown in Fig.~\ref{edx} (c), clearly depicts a four-fold symmetry with sharp circular spots, indicating a good quality of the single crystals .
To further confirm the crystal phase and quality, several single crystals were crushed into powder, and powder X-ray diffraction (XRD) measurement were performed. The obtained XRD pattern is shown in  Fig.~\ref{edx} (d). All diffraction peaks, except those marked with asterisk and originating from residual Bi-flux, can be indexed to the MgAgAs-type crystal structure.

Magnetic measurements were performed in the temperature range of 2–300 K and in magnetic fields up to 7 T using a commercial SQUID magnetometer (MPMS-XL, Quantum Design, USA). The heat capacity was measured from 2 to 300 K via the relaxation method implemented in a Physical Property Measurement System (PPMS-9, Quantum Design, USA). 
For physical property measurements, bar-shaped specimens were cut along the [001] direction using a wire saw.
Electrical transport measurements were carried out over the temperature interval of 2–300 K in magnetic fields up to 7 T using the same PPMS platform. Electrical contacts were affixed to the (100) plane using silver wires and silver epoxy paste. Angle-dependent measurements were conducted using a horizontal rotator.    

The density functional theory (DFT) calculations were done with the VASP package \cite{VASP1,VASP2,VASP3}. The generalized gradient approximation was employed (GGA \cite{GGA}). The $4f$ states of Ho ions were treated as core states. The 600 eV plane-wave cut-off was set. The formation energies of structural defects were calculated with 96-atomic supercells, whereas the band structures were obtained for conventional unit cells of the HH phases. The spin-orbit coupling was included. A full relaxation of unit cell geometry was performed. The 6$\times$6$\times$6 and 12$\times$12$\times$12 {\bf k}-point meshes were used for supercells and unit cells, respectively.  The formation energies of point defects at 0\,K were calculated \cite{defect_theory} as follows:
\begin{equation}
E(V_X) = E_{defect} - E_{ideal} + \mu_X ,
\end{equation}
\begin{equation}
E(I_X) = E_{defect} - E_{ideal} - \mu_X ,
\end{equation}
\begin{equation}
E(X_Y) = E_{defect} - E_{ideal} + \mu_Y - \mu_X ,
\end{equation}
\noindent where $V_X$, $I_X$, and $X_Y$ are vacancy, interstitial, and antisite (X ion occupying Y ion position) defects, respectively. $E_{defect}$ and $E_{ideal}$ are the total energies of defected and ideal systems. The chemical potentials $\mu$ are taken from the total energies per ion in elemental solids. Similar investigations were recently performed for other HH materials \cite{Agarwal2025, hH_defect}.

\section{Results and discussion}

\subsection{Crystal structure}
The crystal structure of HoNiSb is shown in Fig.~\ref{edx}(a). It crystallizes in the cubic half-Heusler struture, which can be described as three interpenetrating face-centered cubic (FCC) sublattices, denoted as $X$, $Y$, and $Z$ with origins at $X_0$ = (0,0,0), $Y_0$ = (0.25, 0.25, 0.25), and $Z_0$ = (0.5, 0.5, 0.5), respectively. The three atomic species can occupy these sublattices in six possible arrangements. However, due to the symmetry equivalence of $X$ and $Z$ sublattices, only three different variants are possible, according to the occupation of the $Y$ sublattice. 

The site preference in HH compounds is primarily governed by the electronegativity difference between the constituent elements.
According to  Pauling electronegativity values ($\chi^0$), the chemical formula $XYZ$ is conventionally arranged in the increasing order of electronegativity, such that $\chi^0_{Ho} < \chi^0_{Ni} < \chi^0_{Sb} $ . Consequently, the most electropositive atom, Ho, occupies the X sublattice, while Ni and Sb forms a zinc-blende-type ($[YZ]^{3-}$) framework.
In the conventional unit cell, Ho occupies the 4a Wyckoff position (0,0,0), Ni occupies the 4c position (1/4, 1/4, 1/4), and Sb occupies the 4b position (1/2, 1/2, 1/2), whereas the 4d site (3/4, 3/4, 3/4) remains vacant. 

Furthermore, the intensity of [200] reflection in the PXRD pattern (see Fig.~\ref{edx}(d)) is substantially stronger than that of the [111] reflection, which is consistent with the proposed atomic arrangement.  If Ho or Sb were instead to occupy the 4c site, the intensity of [111] reflection would be expected to exhibit a higher intensity, as reported in the literature \cite{Hartjes1995}.

\subsection{Experimental results}
\begin{figure*}
\includegraphics[width= 0.8\linewidth]{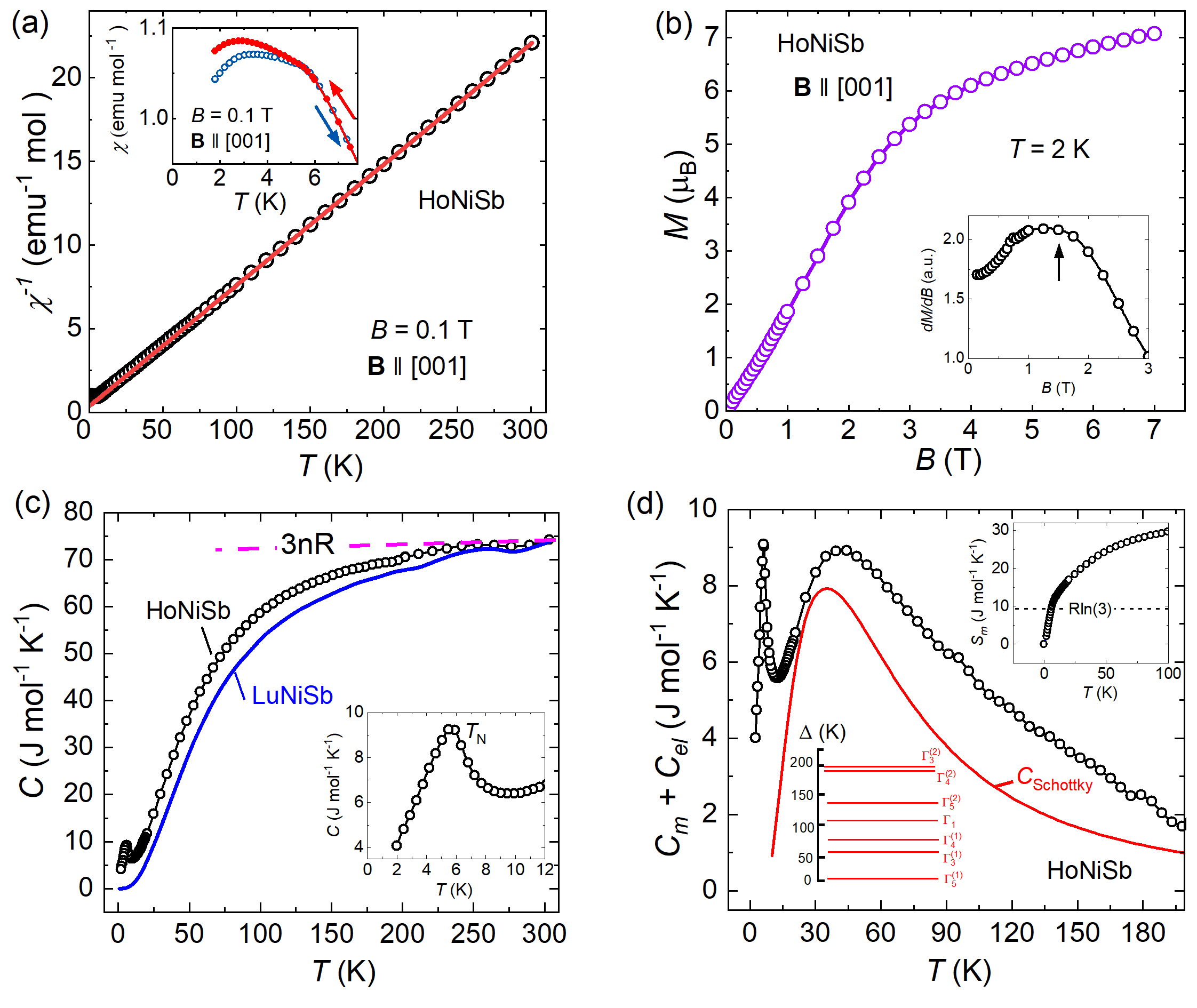}
\caption{(a) Temperature dependence of the inverse magnetic susceptibility of single-crystalline HoNiSb measured in a magnetic field of 0.1~T applied along the crystallographic direction [001]. The red straight line represents the Curie-Weiss fit (see the text). The inset shows the low-temperature magnetic susceptibility data collected as in the main panel upon cooling the sample in zero (blue circles) and finite (red circles) magnetic field. (b) Magnetic field variation of the magnetization of single-crystalline HoNiSb measured at 2~K with magnetic field $\textbf{B}$ $\parallel$ [001]. The inset displays the derivative d$M$/d$B$ as a function of magnetic field. (c) Temperature dependence of the specific heat of single-crystalline HoNiSb. For comparison the specific heat data of LuNiSb are shown (taken from. Ref.~\cite{Agarwal2025}). The inset presents the specific heat measured for HoNiSb at the lowest temperatures. (d) Temperature dependence of the sum of magnetic and electronic contributions to the specific heat of HoNiSb, estimated as explained in the text. The red solid line represents the Schottky contribution calculated based on the CEF splitting scheme derived in Ref.~\cite{Karla1999} and shown next to the curve (cf. the text). The inset displays the temperature variation of the entropy calculated from the data shown in the main panel.}
\label{ms}
\end{figure*}

Fig.~\ref{ms}(a) shows the temperature dependence of the inverse magnetic susceptibility of single-crystalline HoNiSb measured in a magnetic field of 0.1~T applied along the [001] crystallographic direction. As marked by the red solid line, $\chi$($T$) follows the Curie-Weiss (CW) law at high temperatures ($T >$ 100~K), yielding an effective magnetic moment $\mu_{\rm {eff}}$ = 10.6~$\mu_{\rm {B}}$ and the Curie-Weiss temperature $\theta_{\rm {p}}$ = -17.4~K. Notably, the experimental value of $\mu_{\rm {eff}}$ is equal to the theoretical prediction for a free Ho$^{3+}$ ion within the Russell-Saunders coupling scheme. In turn, the negative value of $\theta_{\rm {p}}$ hints at the predominance of antiferromagnetic exchange interactions among the magnetic Ho$^{3+}$ ions. Similar values of the CW parameters have been reported for polycrystalline HoNiSb samples \cite{Karla}. Below about 100~K, $\chi^{-1}$($T$) deviates slightly from linearity, likely due to the crystalline electric field (CEF) effect, as evidenced for this compound by inelastic neutron scattering experiments \cite{Karla1998, Karla1999}.

As shown in the inset of Fig.~\ref{ms}(a), $\chi$($T$) exhibits two subtle features at low temperatures. The anomaly observed near $T_{\rm {N}}$ = 5~K is likely associated with an antiferromagnetic phase transition (see below). Notably, the data collected in the field-cooling (FC) regime slightly bifurcate from the zero-field-cooling (ZFC) curve below this temperature. This irreversibility may suggest a small canting of the magnetic moments from a strictly antiparallel alignment. Another anomaly, appearing as a weak maximum in $\chi$($T$), is observed at $T_{\rm {t}}$ = 2.5~K. Interestingly, this temperature coincides with the Néel temperature assigned to polycrystalline HoNiSb, despite the absence of any clear singularity in the temperature dependence of either the magnetic susceptibility or the electrical resistivity \cite{Karla}. On the other hand, the difference in the low-temperature magnetic behavior of single-crystalline versus polycrystalline HoNiSb may stem from the material's pronounced sensitivity to sample quality, particularly regarding chemical homogeneity and structural defects.

Fig.~\ref{ms} (b) displays the magnetization isotherm of HoNiSb measured at $T$ = 2~K with a field $\textbf{B} \parallel$ [001]. The $M$($B$) curve exhibits a slight inflection near $B$ = 1.25~T (see also the inset showing the derivative d$M$/d$B$ versus $B$), indicative of a weak metamagnetic-like transition. In high magnetic fields, $M$($B$) tends toward saturation, reaching approximately 7~$\mu_{\rm {B}}$ in $B$ = 7~T. This value is reduced compared to the saturation magnetic moment of a free Ho$^{3+}$ ion, equal to $10~\mu_{\rm {B}}$, primarily due to the CEF effects \cite{Karla1999}. 
    
The temperature dependence of the specific heat, $C$, of HoNiSb is shown in Fig.~\ref{ms}(c). Near room temperature, $C$($T$) approaches the Dulong-Petit limit 3$nR$ = 74.8 J mol$^{-1}$ K$^{-1}$ ($n$ = 3 is the number of atoms per formula unit and $R \approx$ 8.314 J mol$^{-1}$ K$^{-1}$ is the gas constant). At low temperatures, $C$($T$) exhibits a $\lambda-$ type anomaly that manifests the second-order AFM phase transition. As can be seen more clearly in the inset to Fig.~\ref{ms}(c), no feature is visible in the specific heat near $T_{\rm {t}}$, thus rising some doubts about the actual nature of the anomaly found in $\chi$($T$).

To evaluate the magnetic contribution to the specific heat of HoNiSb, the lattice component was approximated by the heat capacity of the nonmagnetic reference compound LuNiSb. The $C(T)$ data for the latter, taken from Ref.~\cite{Agarwal2025}, are also displayed in Fig.\ref{ms}(c). Initially, the electronic contribution of LuNiSb (quantified by the Sommerfeld coefficient $\gamma$ = 3~mJ mol$^{-1}$ K$^{-2}$ \cite{Agarwal2025}) was removed from its total heat capacity. The resulting lattice term was then subtracted from the $C$($T$) data of HoNiSb. Consequently, the combined magnetic $C_{\rm {m}}$ and electronic $C_{\rm {el}}$ heat capacity was derived and is presented in Fig.~\ref{ms}(d). Besides the AFM peak at $T_{\rm {N}}$, a broad maximum centered around 40~K is observed. The latter feature originates from the CEF effects and can be interpreted in the light of earlier results reported for HoNiSb \cite{Karla1999}. Generally, in a cubic CEF potential, the ground multiplet $^5I_8$ of Ho$^{3+}$ ion splits into seven levels: a singlet $\Gamma_1$, two doublets $\Gamma_3^{(1)}$ and $\Gamma_3^{(2)}$, two triplets $\Gamma_4^{(1)}$ and $\Gamma_4^{(2)}$ and two triplets $\Gamma_5^{(1)}$ and $\Gamma_5^{(2)}$. According the inelastic neutron diffraction studies \cite{Karla1999}, the electronic ground state in HoNiSb is the $\Gamma_5^{(1)}$ triplet, followed by the $\Gamma_3^{(1)}$ doublet at 4.8~meV, and the $\Gamma_4^{(1)}$ triplet at 6.6~meV (see the CEF scheme in Fig.~\ref{ms}(d)). The thermal population of these excited states gives rise to the pronounced Schottky-like anomaly, which can be calculated from the formula \cite{Tari2003}

\begin{equation}
   C_{\mathrm{Shottky}} = R\frac{\sum_i g_ie^{-\Delta_i/T}\sum_ig_i\Delta_i^2e^{-\Delta_i/T}-[\sum_ig_i\Delta_ie^{-\Delta_i/T}]^2}{T^2[\sum_ig_ie^{-\Delta_i/T}]^2} 
\label{shottky}
\end{equation}

\noindent where $\Delta_i$ stands for the energy of the $i$ CEF level, and $g_i$ is its degeneracy. As can be inferred from Fig.~\ref{ms}(d), the calculated Schottky contribution in HoNiSb exhibits a pronounced maximum near 40~K, which is consistent with the experimental data. The quantitative difference between the experimental curve and $C_{\rm {Shottky}}$($T$) can be primarily attributed to the electronic contribution $C_{\rm {el}}$. However, considering the likely presence of structural defects that may lower the ideal cubic symmetry, one should also consider the possibility that the actual CEF splitting scheme deviates from the one reported in Ref.~\cite{Karla1999}.

The inset to Fig.\ref{ms}(d) shows the temperature variation of the magnetic entropy $S_{\rm m}$, calculated by integrating the data presented in the main panel. Notably, the value of $S_{\rm m}$ recovered up to $T_{\rm N}$ reaches approximately $R\ln 3$, as expected for a triplet ground state. However, at higher temperatures, the magnetic entropy exceeds the theoretical value of $R\ln17$ expected for the full 17-fold degeneracy of the Ho$^{3+}$ multiplet (not shown). This overshoot likely stems from the unresolved electronic contribution within the analyzed data, combined with potential inaccuracies in the subtraction of the lattice background at elevated temperatures.

\begin{figure*}
\includegraphics[width= 0.8\linewidth]{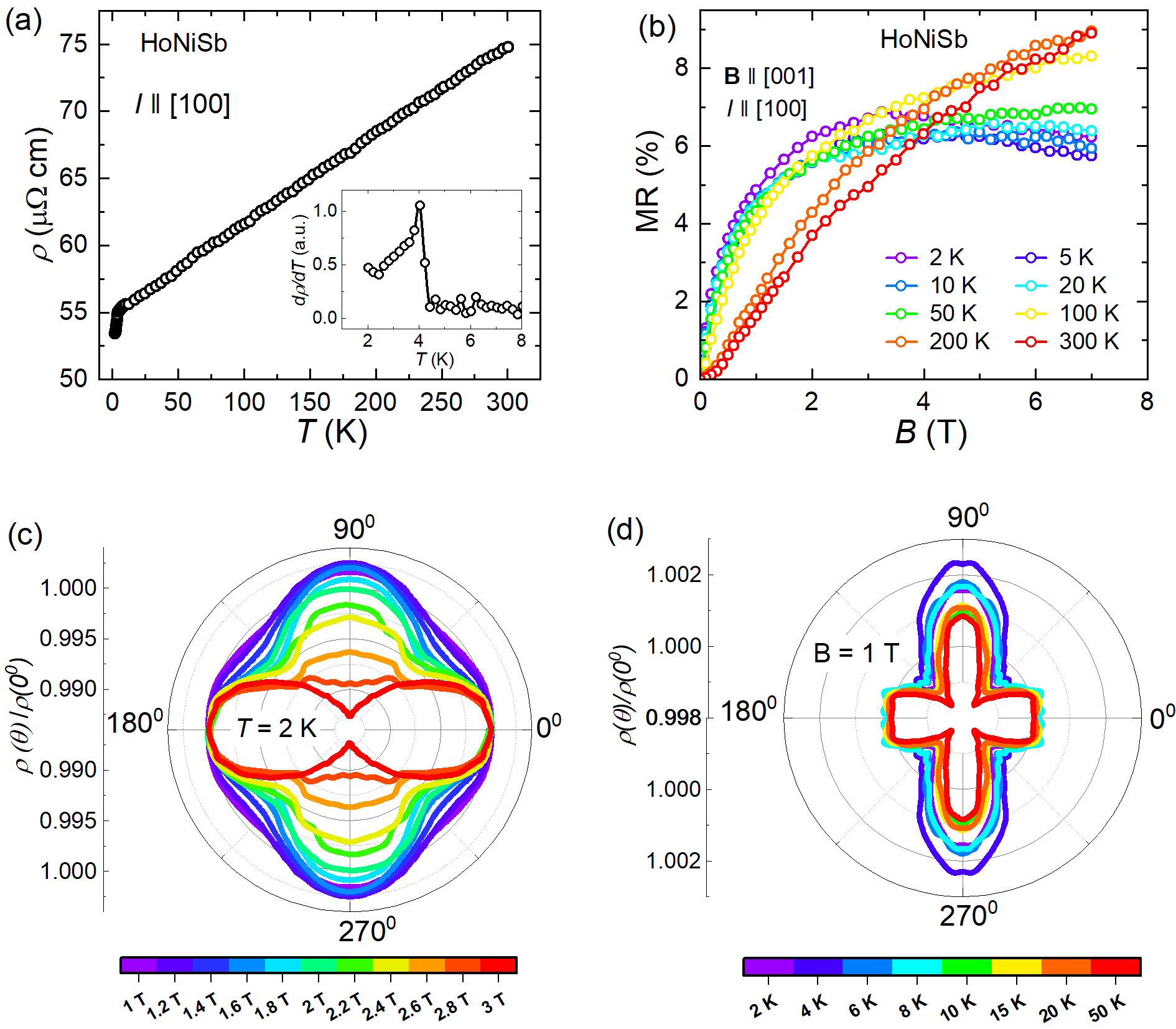}
\caption{(a) Temperature variation of the electrical resistivity of single-crystalline HoNiSb measured with electric current flowing along the [100] crystallographic direction. The inset shows the temperature derivative of the resistivity at low temperatures. (b) Magnetoresistance isotherms of single-crystalline HoNiSb taken at different temperatures for $\textbf{B}$ $\parallel$ [001] and $I$ $\parallel$ [100] axis. (c) Polar plots of the angular dependencies of the normalized electrical resistivity measured at 2~K in different magnetic fields ($I$ $\parallel$ [100]). (d) Polar plots of the angular dependencies of the normalized electrical resistivity measured in a field of 1~T at different temperatures ($I$ $\parallel$ [100]).}
\label{res}
\end{figure*}

Fig.~\ref{res}(a) presents the temperature dependence of the electrical resistivity, $\rho$, of single-crystalline HoNiSb measured with electric current flowing along the [100] direction. The resistivity decreases upon cooling, exhibiting metallic behavior; however, the observed RRR value of approximately 1.4 is significantly lower than that expected for pure metals. Previously, polycrystalline HoNiSb samples were reported either as narrow-band semiconductors \cite{Pierre2000, Karla1998} or as bad metals \cite{Ciesielski1}. Specifically, in Ref.\cite{Sportouch1998}, the compound was described as an indirect band-gap semiconductor with a small gap of approximately 0.09~eV. Consequently, intrinsic defects or structural disorder can easily shift the Fermi level, leading to substantial variations in the electronic properties. Similar behavior was recently postulated for single-crystalline DyNiSb \cite{Agarwal2025}, where theoretical calculations demonstrated that atomic disorder can induce a finite density of states (DOS) at the Fermi level. This gives rise to metallic-like conduction, in contrast to the semiconducting behavior expected for the ideal, disorder-free material.

The AFM transition in HoNiSb manifests itself as a distinct kink in $\rho$($T$) (see also the inset to Fig.~\ref{res}(a), which shows the derivative d$\rho$/d$T$). The resistivity drop below this feature originates from the suppression of spin-disorder scattering in the magnetically ordered state. Notably, the anomaly in $\rho(T)$ appears at a slightly lower temperature than the $T_{\rm N}$ value determined from the thermodynamic measurements. 
     
The longitudinal ($\textbf{B} \parallel I$) and transverse ($\textbf{B} \perp I$) magnetoresistance are almost isotropic at all temperatures. The MR isotherms of single-crystalline HoNiSb, measured with $I \parallel$ [100] and $B \parallel$ [001], are shown in Fig.~\ref{res}(b). At low temperatures ($T \leq$ 50~K), MR initially increases in weak magnetic fields ($B <$ 1~T), gradually evolves into a broad hump at intermediate fields, and subsequently decreases at higher fields. The negative MR contribution in the high-field regime can be attributed to the de Gennes-Friedel (dGF) mechanism, in which an applied magnetic field aligns the localized spins, thereby reducing the spin-disorder scattering of conduction electrons. Above 50~K, MR remains positive, increases monotonically with the applied field, and reaches approximately 9\% at 7~T without showing any sign of saturation. Besides the classical Lorentz contribution, the positive MR may arise from atomic disorder-induced localization of charge carriers and/or the shifting of electronic bands via $d-f$ interactions \cite{Shapira1974}. The overall MR behavior of single-crystalline HoNiSb stands in stark contrast to the large negative MR (MR = $-27$\% in $B$ = 4~T), previously reported for polycrystalline samples \cite{Pierre2000, Karla1998}.

Figure \ref{res}(c) displays the angular dependence of the electrical resistivity of HoNiSb measured at $T$ =2~K in various magnetic fields. The data are plotted in polar representation as a function of the angle $\theta$ between the current ($I \parallel$ [100]) and the magnetic field rotating in the (100) plane. The $\rho$($\theta$) data were normalized to their value at 0$\degree$. In weak magnetic fields, the angular dependence exhibits a distinct four-fold ($C_4$) symmetry that transitions into a two-fold ($C_2$) symmetry with increasing field, reflecting the growing influence of the Lorentz force. However, as shown in Fig.\ref{res}(d), the $C_4$ periodicity remains evident up to 50~K under an external magnetic field of 1~T.     
    
The higher order symmetry in $\rho$($\theta$) may originate from the crystal lattice, the magnetic structure, or the Fermi surface topology \cite{Collaudin2015}. HoNiSb crystallizes in a non-centrosymmetric cubic structure, in which the [100] axis possess a two-fold symmetry. However, the magnetic sublattice of Ho ions occupies a face-centered cubic (FCC) structure. Therefore, in the magnetically ordered phase, the four-fold symmetry could potentially arise from the Ho magnetic sublattice, as previously discussed for TbPtBi \cite{chen2023}. In that system, magnetic torque measurements revealed a four-fold symmetry that transitions to two-fold at elevated temperatures in a field of 1~T. In the present case, however, the clear $C_4$ symmetry persists in low fields up to 50~K, which is significantly higher than the ordering temperature. Consequently, the magnetic symmetry cannot be the sole reason for the four-fold periodicity observed in $\rho$($\theta$). A similar temperature-independent four-fold symmetry was reported, for example, in the flat-band topological metal Pd$_3$Pb \cite{Ghimire2018}. 

The electronic bands in HH compounds are known to be highly susceptible to external magnetic fields and often undergoing significant modifications. Such changes in the electronic band structure are typically reflected in  anisotropic magnetoresistance \cite{chen2023, HoPtBi, Agarwal}. In the present case, the absence of a significant temperature dependence across $T_{\rm N}$, together with the observed evolution, suggests that these features most likely reflect the symmetry of the Fermi surface, similar to the behavior reported for the sister compound DyNiSb \cite{Agarwal2025}. Thus, the field-driven crossover from four-fold to two-fold symmetry in HoNiSb likely indicates a reconstruction of the Fermi surface induced by the external magnetic field.

\subsection{Computational results}

\begin{figure}
\includegraphics[width= \linewidth]{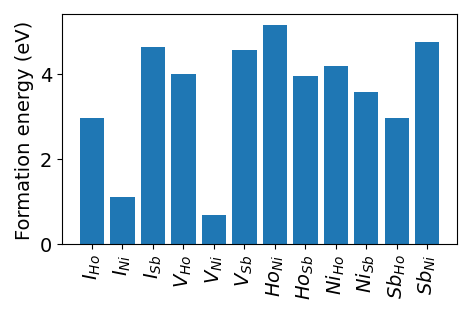}
\caption{Formation energies of point defects for HoNiSb calculated from first principles.}
\label{DFT_FE}
\end{figure}

Next, we discuss defect formation in HoNiSb and compare the electronic band structure of the ideal crystal with those containing defects. The formation energies of various point defects in HoNiSb, obtained from the total-energy DFT calculations, are presented in Fig.~\ref{DFT_FE}. As recently reported for DyNiSb \cite{Agarwal2025}, the presence of Ni vacancies and Ni interstitial ions in Ni-based antimonides is likely due to the relatively small formation energies of these defects. In HoNiSb, $V_{\rm Ni}$ is energetically more favorable than $I_{\rm Ni}$. Similar investigations for Ni-based HH stannides have revealed a strong tendency toward the formation of interstitial Ni ions because of the very low formation energy of this point defect in those materials \cite{hH_defect}. High concentrations of point defects are believed to be responsible for the narrower band gaps observed in many HH phases compared with the theoretical predictions for their ideal crystal structures \cite{hH_defect}. The weak metallic character observed experimentally in single-crystalline {\it RE}NiSb may likewise be explained by high concentrations of $V_{\rm Ni}$ and  $I_{\rm Ni}$.
Furthermore, a high concentration of antisite defects in HoNiSb is unlikely because the formation energies of these defects are relatively large.

\begin{figure*}
\includegraphics[width= 0.8\linewidth]{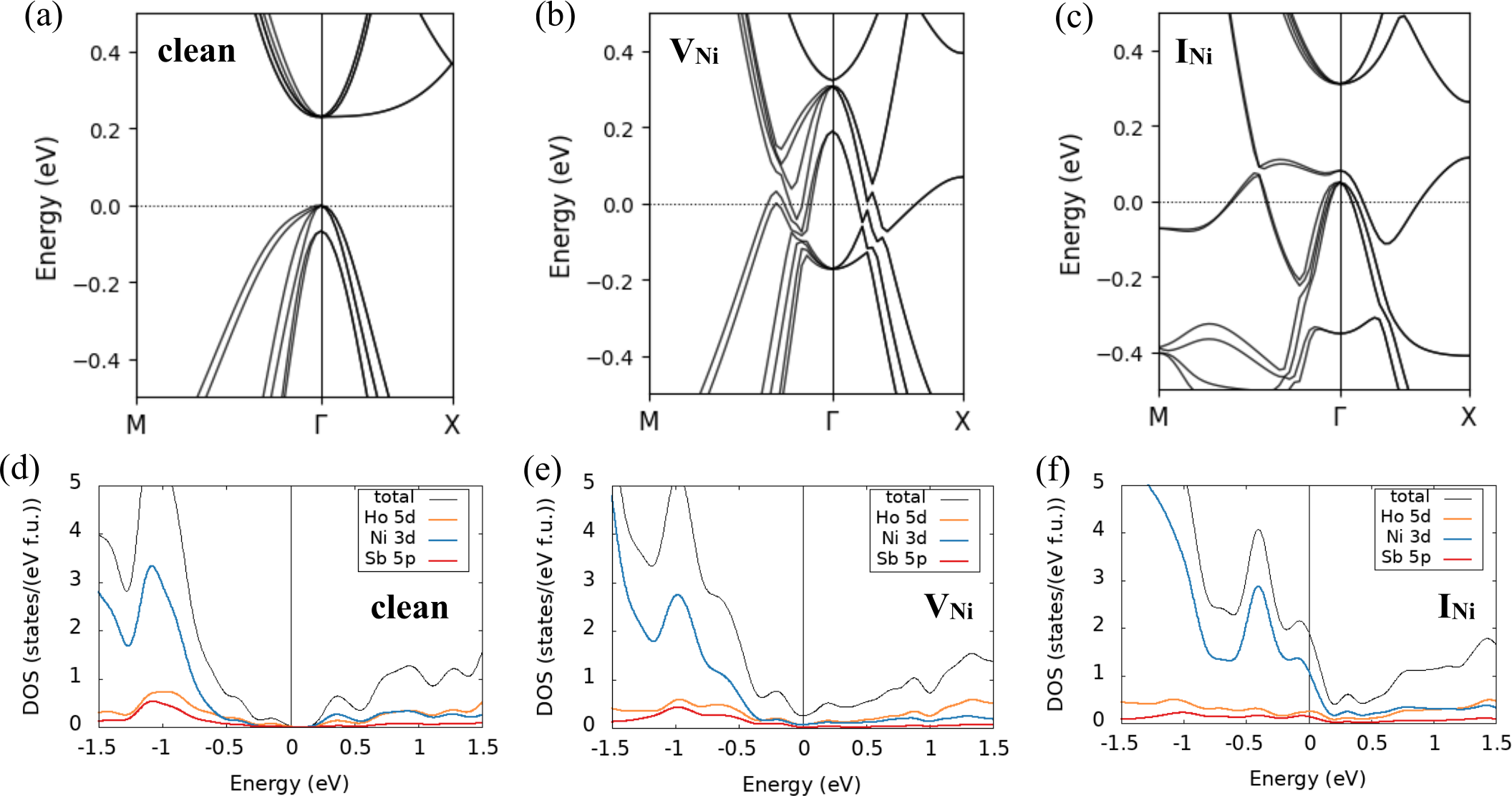}
\caption{Band structures (a-c) and density of states (d-f) obtained for HoNiSb assuming an ideal structure, Ni vacancy, and Ni interstitial ion, respectively.}
\label{DFT_BANDS}
\end{figure*}

As depicted in Fig. \ref{DFT_BANDS} (a), the calculated band structure suggests semiconducting character of HoNiSb. Similar results were also published for other antimonides based on full-potential DFT calculations employing the Tran-Blaha exchange-correlation functional \cite{Winiarski2019}, which was developed for accurate studies of the electronic structures of semiconductors and oxides. The presence of $V_{\rm Ni}$ in HoNiSb leads to clearly metallic character of this compound, as illustrated in Fig \ref{DFT_BANDS} (b). As expected, this effect is further enhanced in the presence of interstitial Ni ions, as shown in Fig. \ref{DFT_BANDS} (c). The Fermi surface (FS) of HoNiSb containing $V_{\rm Ni}$ exhibits bigger hole-like sheets than electron-like pockets, whereas the latter become more prominent in the system containing $I_{\rm Ni}$. The relatively small and numerous hole-like and electron like FS pockets found in these systems may account for the four-fold symmetry of the FS and the magnetic field-driven change in its  topology. 

The effect of Ni vacanccies and interstitial Ni atoms on the total DOS in the vicinity of the Fermi level is very pronounced, as shown in Fig. \ref{DFT_BANDS}(d)-(f). The presence of $V_{\rm Ni}$ leads to the pseudo-gap like DOS profile, which is consistent with the weakly metallic character of the samples. In contrast, the Fermi level in the system containing  $I_{\rm Ni}$ is located on a steep slope of the DOS. As a result, the total DOS at the Fermi level is significantly enhanced in this case.

\section{Conclusions}
Single crystals of HoNiSb  were synthesized using the flux method. HoNiSb orders antiferromagnetically near 5~K due to the trivalent Ho$^{3+}$ ions. The AFM nature of HoNiSb was confirmed by magnetic susceptibility, heat capacity, and electrical resistivity measurements. The specific heat of HoNiSb exhibits a distinct Schottky contribution consistent with a triplet ground state, in agreement with previous inelastic neutron scattering studies. The resistivity of this compound shows poor metallic conductivity, likely resulting from significant disorder-induced scattering. Our DFT calculations further support the metallic character of HoNiSb. The positive magnetoresistance observed in HoNiSb decreases in high magnetic fields, which is attributed to the field-induced polarization of the Ho magnetic moments. Angular magnetoresistance measurements revealed a robust four-fold symmetry, originating from the topology of the Fermi surface.

In light of previous reports on $RE$NiSb compounds, our experimental and theoretical findings suggest that Ni-based half-Heusler alloys may possess intrinsic structural disorder that strongly influences their physical properties by modifying the electronic band structure.

\section{Acknowledgment}
This work was supported by National Science Centre (NCN, Poland) under project No. 2021/40/Q/ST5/00066. 
The electronic structure calculations were performed at the Wroclaw Center for Networking and Supercomputing (Project No. 158).

\bibliographystyle{elsarticle-num} 
\bibliography{mybib}

\end{document}